# Frequency Locking of Self-Excited Vapor-Rich Bubble Oscillations Induced by Laser Power Modulation

*Kyoko Namura*, Shin Nakajima, Yosei Noda, Natsuhiko Yoshinaga, Junnosuke Okajima, and Motofumi Suzuki*

K. Namura, S. Nakajima, Y. Noda, M. Suzuki
Department of Micro Engineering, Kyoto University, Kyoto Daigaku-Katsura, Nishikyo-ku, Kyoto 615-8540, Japan.
E-mail: namura.kyoko.2s@kyoto-u.ac.jp

N. Yoshinaga
Department of Complex and Intelligent Systems, Future University Hakodate, Kamedanakano-cho 116-2, Hokkaido 041-8655, Japan.

J. Okajima
Institute of Fluid Science, Tohoku University, 2-1-1 Katahira, Aoba-ku, Sendai, 980-8577, Japan.

Funding: This study was supported by JST FOREST Program (Grant Numbers JPMJFR203N and JPMJFR2140). It was also financially supported by a collaborative research project between Kyoto University and Mitsubishi Electric Corporation on Evolutionary Mechanical System Technology.

Photothermally generated microbubbles exhibit self-excited oscillations, but their frequency control remains largely unexplored. Here, the frequency response of photothermally generated microbubbles to temporally modulated laser heating is investigated experimentally and numerically. Vapor-rich microbubbles with radii of ~8 μm are generated in degassed water by focusing a continuous-wave laser onto an $FeSi_2$ thin film. Under constant laser irradiation at 30 mW, the bubbles exhibit stable self-excited oscillations at approximately 0.5 MHz. When the laser power is periodically switched between 0 and 60 mW, the bubble oscillation frequency locks to the laser-power modulation frequency over 0.35–0.55 MHz and to half the modulation frequency over 0.80–0.95 MHz. A simplified numerical model incorporating transient heat storage in the glass substrate reproduces the observed synchronization behavior. The analysis shows that the subsequent bubble oscillation period is determined by the substrate temperature during the heat-exchange period when the bubble radius becomes smaller than the heated region. The range of substrate temperature variation therefore determines the modulation-frequency range over which frequency locking occurs. These results demonstrate that temporal photothermal modulation enables tuning of the oscillation frequency of photothermally generated microbubbles and provides insight into synchronization in thermally driven microbubble systems.

# 1. Introduction

Oscillations of microscale bubbles play an important role in a wide range of fields, including cavitation,[1-4] biomedical applications,[5, 6] and microfluidics.[7, 8] Consequently, extensive studies have been devoted to understanding the mechanisms of bubble oscillation driven by pressure excitation or phase change,[9, 10] as well as the surrounding flows induced by oscillating bubbles.[11, 12] In particular, acoustic control of bubble oscillations has achieved remarkable success and enabled numerous applications, including ultrasound imaging,[13, 14] microfluidic mixing,[15, 16] generation of complex flow fields,[17] manipulation of particles and biological cells,[18-20] and propulsion of microrobots.[21, 22] Acoustic excitation offers excellent control over oscillation frequency and amplitude while allowing many bubbles to be driven simultaneously in phase. However, even at an ultrasonic frequency of 1.5 MHz, the acoustic wavelength in water is approximately 1 mm, making it difficult to independently control the oscillation of individual bubbles arranged at micrometer-scale spacing. Such a capability would enable fluid manipulation with much higher spatial resolution and greater spatiotemporal flexibility than those achievable with conventional acoustically driven bubbles.

A promising alternative is the use of vapor-rich bubbles generated by localized heating, which exhibit sustained self-excited oscillations on the heating surface.[23-28] Because each bubble is locally excited by its own heat source, this approach provides a promising platform for independently controlling the oscillations of individual bubbles with distinct phases. Under continuous heating, bubbles with diameters of approximately 10 μm undergo self-excited oscillations at sub-megahertz frequencies. Because these bubbles repeatedly grow and nearly disappear through phase change, they exhibit extremely large oscillation amplitudes and generate intense surrounding flows with velocities reaching 1 m $s^{-1}$.[29, 30] Therefore, such bubbles are attractive not only as oscillators but also as microscale fluidic actuators. As each bubble oscillates autonomously, neighboring bubbles separated by several tens of micrometers can be synchronized into in-phase or anti-phase oscillation modes.[31, 32] If the oscillation phase of each bubble could be selected independently, arbitrary collective oscillation modes could potentially be realized. However, under temporally constant heat input, the oscillation phase is determined stochastically by the timing of bubble nucleation and the subsequent growth process, making active phase selection difficult. Although the oscillation frequency of self-excited bubbles can be adjusted by parameters such as heater size and heat flux density,[25, 27] the selected frequency remains susceptible to environmental variations, such as changes in ambient temperature during heating. Thus, robust control of the oscillation frequency and phase under a constant heat input remains challenging. A promising strategy to overcome this limitation is to periodically modulate the heat input to lock the frequency and phase of the self-excited oscillation, thereby enabling active control of bubble dynamics. Previous studies have investigated periodically modulated photothermal heating using pulsed lasers[33-35] and temporally modulated continuous-wave lasers.[36, 37] However, most of these studies focused either on the response of bubbles to single short laser pulses or on modulation frequencies much lower than the natural oscillation frequency of the bubbles. Consequently, the dynamics that emerge when the modulation frequency approaches the intrinsic frequency of self-excited bubble oscillations remain largely unexplored.

In this study, the laser intensity was periodically modulated using an acousto-optic modulator to introduce a time-dependent heat input into a photothermal bubble generation system. By systematically varying the laser modulation frequency in the vicinity of the natural oscillation frequency of the bubble, we investigated whether the oscillation of a self-oscillating photothermal bubble synchronized with the external modulation. The bubble oscillation synchronized with the laser-power modulation: the bubble oscillation frequency locked to the modulation frequency over 0.35–0.55 MHz and to half the modulation frequency over 0.80–0.95 MHz. Furthermore, a numerical model incorporating the substrate temperature successfully reproduced the observed synchronization dynamics and revealed that the substrate temperature during the period when the bubble was sufficiently small to allow heat transfer from the substrate played a key role in determining the oscillation frequency. The present study provides fundamental insights into the mechanism of self-oscillating bubbles generated by localized heating and offers a new approach for the dynamic control of oscillatory flows and bubble array systems.

## 2. Experiments

First, amorphous $FeSi_2$ thin films were prepared as photothermal conversion films. Details of the thin-film preparation procedure can be found in our previous study.[27] A brief description of the procedure is provided below. An $FeSi_2$ thin film was deposited on a glass substrate via radio-frequency magnetron sputtering using an $FeSi_2$ target (purity: 99.9 %). The base pressure of the deposition chamber was below $3 \times 10^{-4}$ Pa. Subsequently, Ar was introduced as the sputtering gas at a flow rate of 9 sccm. Sputtering was performed at room temperature. During deposition, the total gas pressure was maintained at 0.86 Pa, and the substrate was rotated at 10 rpm. A 50 nm-thick $FeSi_2$ layer was deposited on the glass substrate. The resulting thin film exhibited an optical absorptance of 0.32 at a wavelength of 785 nm, corresponding to the wavelength of the laser used in the subsequent photothermal heating experiments. The absorptance was determined from reflectance and transmittance measurements. The prepared $FeSi_2$ thin films were cut into pieces measuring 8 mm × 25 mm and mounted inside a quartz cell (10 mm × 10 mm × 35 mm) using a pair of magnets. The cell was filled with degassed water prepared by sonication of ultrapure water (18.2 MΩ cm; Millipore Direct-Q UV3, Merck) under vacuum for at least 20 min. The cell was sealed to prevent non-condensable gases from diffusing back into the water.

The prepared fluid cells were then placed in the optical setup shown in **Figure 1**. To generate microbubbles in the degassed water, a continuous-wave laser with a wavelength of 785 nm (06-MLD, Cobolt) was focused onto the $FeSi_2$ thin film from the rear side of the glass substrate. Before the thin film was irradiated, the laser beam was modulated using an acousto-optic modulator (AOM) (AOMO 3080-125, Gooch & Housego). The AOM enables on–off control of the laser power at frequencies of up to 80 MHz by selectively using only the zeroth-order transmitted beam. Using this capability, the laser power was modulated with a square wave at frequencies ranging from 0.05 to 1.00 MHz with a duty cycle of 50 %. The laser beam transmitted through the AOM was focused onto the $FeSi_2$ thin film using a 20× microscope objective. The laser power at the thin-film surface was set to 60 mW during the “on” state and 0 mW during the “off” state. For comparison, experiments were also conducted under continuous laser irradiation at a constant power of 30 mW, corresponding to the time-averaged laser power under the modulation conditions. The laser spot was measured and adjusted using Camera 1 (HXC20, Baumer) with a 10× objective, resulting in a nearly Gaussian profile. The laser spot radius ($1/e^2$) on the film was adjusted to 5.3 μm. Bubbles generated at the laser spot were observed from a direction nearly parallel to the substrate surface using Camera 2 (HPV-X2, Shimadzu) with a 20× objective. The camera frame rate was set to 5 Mfps. Each shot consisted of 256 frames recorded over 51.2 μs. The camera was synchronized with a pulsed laser (640 nm, Cavilux Smart UHS, Cavitar) with a pulse width of 70 ns, which was used to illuminate the bubbles. The illumination laser used for the camera had a sufficiently low power density at the photothermal conversion film that it did not affect the bubble dynamics. A short-pass filter was placed in front of the camera to prevent the 785 nm laser light used for photothermal heating from entering the camera.

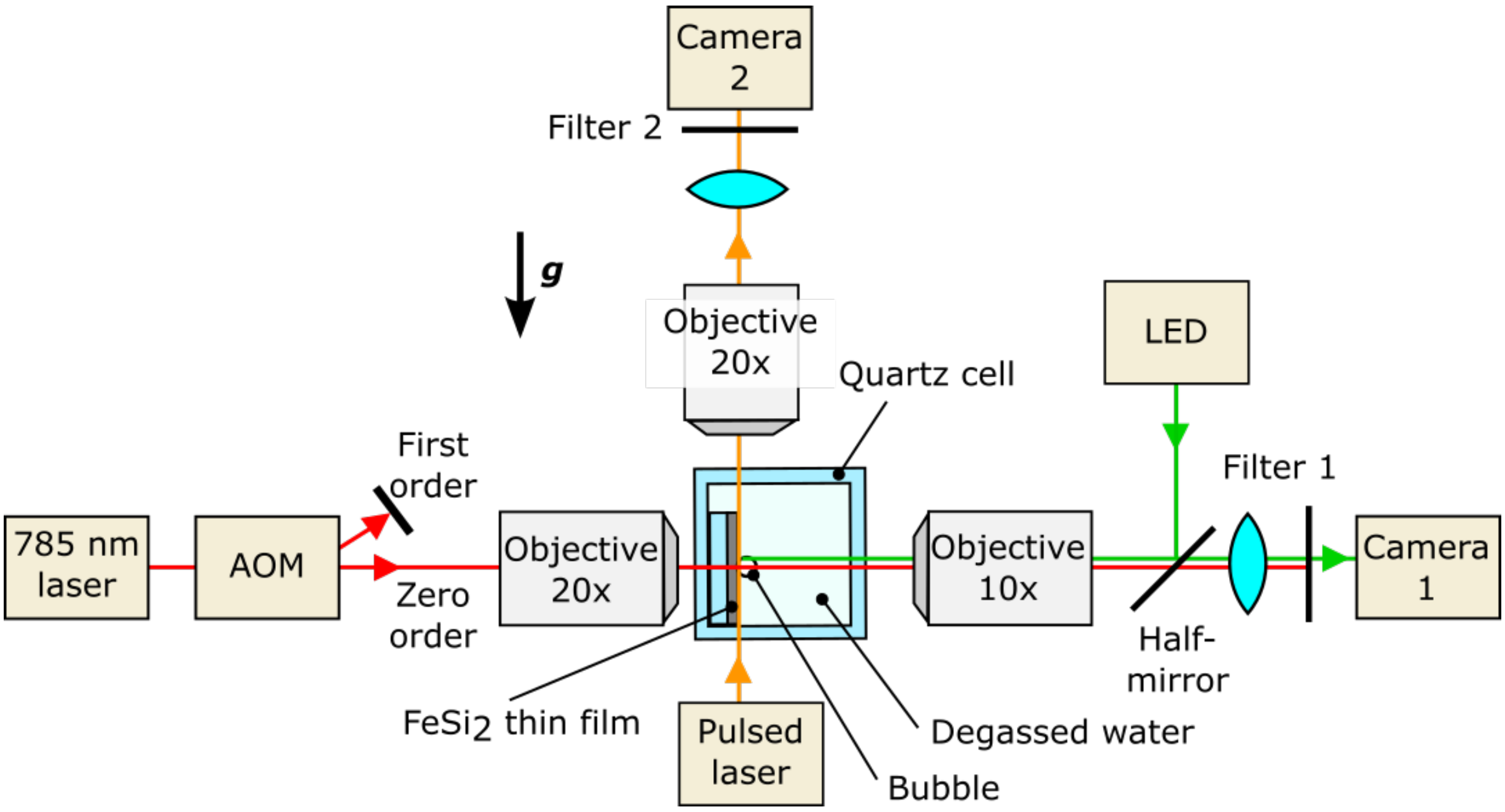

**Figure 1.** Schematic drawing of the experimental setup. A continuous-wave laser with a wavelength of 785 nm is focused onto the $FeSi_2$ thin film from the rear side of the substrate through a 20× objective. The laser power is temporally modulated using an acousto-optic modulator. The laser spot size on the film is measured using Camera 1. Images of the generated bubbles are recorded under pulsed laser illumination from a direction nearly parallel to the substrate surface using Camera 2. A short-pass filter is placed in front of Camera 2 to block the 785 nm laser light. The black arrow ***g*** indicates the direction of gravitational force.

## 3. Results and Discussion

### 3.1. Experimental Characterization of Bubble Oscillations and Frequency Locking

**Figure 2**(a)–2(c) show the typical temporal variations in laser power, whereas Figure 2(d)–2(f) present representative time-series images covering at least one oscillation cycle of the bubble. As shown in Figure 2(a), a bubble was first generated using a temporally constant laser power of 30 mW without modulation. A vapor-rich bubble with a radius of approximately 8 μm formed at the laser spot and exhibited self-excited oscillations. Figure 2(d) shows a representative oscillation cycle of the bubble in a time series, demonstrating large-amplitude oscillations during which the bubble grew and nearly collapsed within approximately 2 μs. The region indicated by the yellow dashed line corresponds to the mirror image of the bubble reflected at the thin-film surface. In reality, a single bubble with a nearly hemispherical shape was generated at the laser spot. In agreement with previous studies,[27, 32] the bubble underwent

self-excited oscillations even under temporally constant laser irradiation owing to repeated evaporation and condensation at the locally heated spot. To modulate the bubble oscillations, the laser power was periodically switched between 0 and 60 mW at modulation frequencies ranging from 0.05 to 1.00 MHz. When the modulation period was comparable to the natural oscillation period of approximately 2 μs, corresponding to modulation frequencies of 0.35–0.55 MHz, the bubble oscillation period changed to synchronize with the laser modulation period (Figure 2(b), 2(c), 2(e), and 2(f)). For example, when the laser power was modulated between 0 and 60 mW at 0.35 MHz, as shown in Figure 2(b), the modulation period was approximately 2.8 μs. Correspondingly, the bubble oscillated with the same period of approximately 2.8 μs, as shown in Figure 2(e). Likewise, when the laser power was modulated at 0.55 MHz, corresponding to a modulation period of approximately 1.8 μs (Figure 2(c)), the bubble oscillated with the same period of approximately 1.8 μs (Figure 2(f)). Despite having the same time-averaged laser power as the continuous 30 mW irradiation shown in Figure 2(a), the bubble oscillation period varied substantially from approximately 1.8 to 2.8 μs, depending on the modulation frequency.

To investigate the bubble oscillations in more detail, the bubble radius was defined as half of the bubble width, and its temporal evolution was extracted from the images (**Figure 3**). Figure 3(a) corresponds to the case in which the bubble was irradiated with a temporally constant laser power of 30 mW (Figure 2(a)), in which the maximum bubble radius remained nearly unchanged from cycle to cycle. The apparent variation in the minimum radius arises from limited temporal sampling, which prevents accurate determination of the exact moment of bubble collapse. When the laser power was switched between 0 and 60 mW, the bubble oscillation amplitude exhibited large cycle-to-cycle fluctuations at modulation frequencies of 0.30 and 0.60 MHz (Figure 3(b) and 3(e)). In contrast, the oscillation amplitude remained relatively stable at modulation frequencies between 0.35 and 0.55 MHz and around 0.85 MHz. In the present experiments, the phase relationship between the bubble oscillation and the laser on/off cycle could not be reliably determined. To avoid capturing the transient response, high-speed imaging was performed several seconds after periodic on/off modulation of the laser power was initiated. Because of this delay, the relative timing between the modulation waveform and image acquisition could not be determined with an uncertainty sufficiently smaller than the bubble oscillation period. Accordingly, the following analysis focuses on frequency locking rather than phase locking.

**Figure 4** shows the Fourier spectra obtained from the temporal variations in bubble radius shown in Figure 3. To reduce spectral leakage caused by the finite length of the time-series data, the mean value was removed, and a Hann window was applied before performing the Fourier transform. The vertical black dashed lines indicate the laser modulation frequency, whereas the green dash-dotted lines indicate half of the laser modulation frequency. As shown in Figure 4(a), when the laser power was maintained at a constant 30 mW, a sharp peak appeared at 0.51 MHz, indicating that the bubble oscillated stably at this frequency. Higher-order peaks also appeared because the temporal variation in bubble radius was not a pure sinusoidal waveform. Therefore, in this study, we focused on the fundamental oscillation frequency of the bubble and did not discuss the higher-order peaks. In contrast, Figure 4(b)–4(f) show the results obtained when the laser power was switched on and off between 0 and 60 mW. At modulation frequencies of 0.35 and 0.55 MHz, where the bubble oscillation was relatively stable, the bubble oscillation frequency coincided with the laser modulation frequency (Figure 4(c) and 4(d)). At 0.85 MHz, the bubble oscillation frequency coincided with half of the laser modulation frequency (Figure 4(f)). In contrast, at modulation frequencies of 0.30 and 0.60 MHz, no clear agreement was observed between the laser modulation frequency and the bubble oscillation frequency.

**Figure 5** summarizes the Fourier spectra of the temporal variations in bubble radius over a wide range of laser power modulation frequencies. The horizontal axis represents the laser power modulation frequency, $f_{\mathrm{laser}}$, and the vertical axis represents the bubble oscillation frequency, $f_{\mathrm{bubble}}$. Brighter regions indicate frequencies at which strong peaks were observed in the Fourier spectra. The white dashed and dash-dotted lines correspond to $f_{\mathrm{laser}} = f_{\mathrm{bubble}}$ and $f_{\mathrm{laser}} = 2 f_{\mathrm{bubble}}$, respectively. When $f_{\mathrm{laser}}$ is below 0.2 MHz, a strong peak is observed at $f_{\mathrm{laser}} = f_{\mathrm{bubble}}$. This is primarily because the bubble undergoes self-excited oscillations during the “on” state of the laser, whereas it tends to collapse during the “off” state. As a result, peaks appear not only at the laser modulation frequency but also at frequencies associated with the bubble’s self-excited oscillations during the laser “on” state (see **Section S1**, Supporting Information). Interestingly, in the range of 0.35–0.55 MHz, the condition $f_{\mathrm{laser}} = f_{\mathrm{bubble}}$ is satisfied, whereas in the range of 0.80–0.95 MHz, $f_{\mathrm{laser}} = 2 f_{\mathrm{bubble}}$ is satisfied.

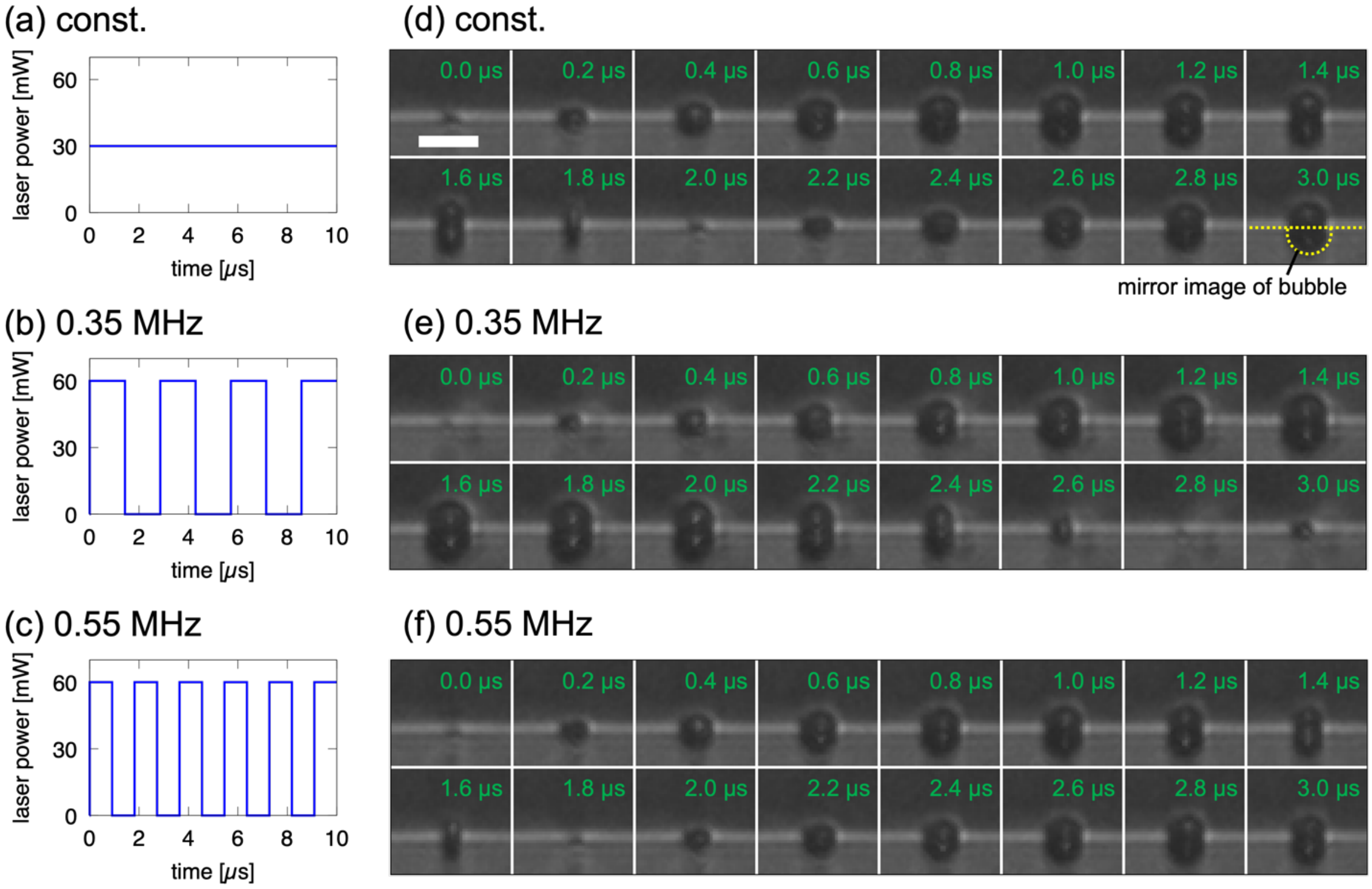

**Figure 2.** (a)–(c) Temporal variations in laser power during photothermal heating. (d)–(f) Representative time-series microscopy images showing at least one oscillation cycle of the bubble generated under the laser irradiation conditions shown in (a)–(c). Scale bar: 20 μm.

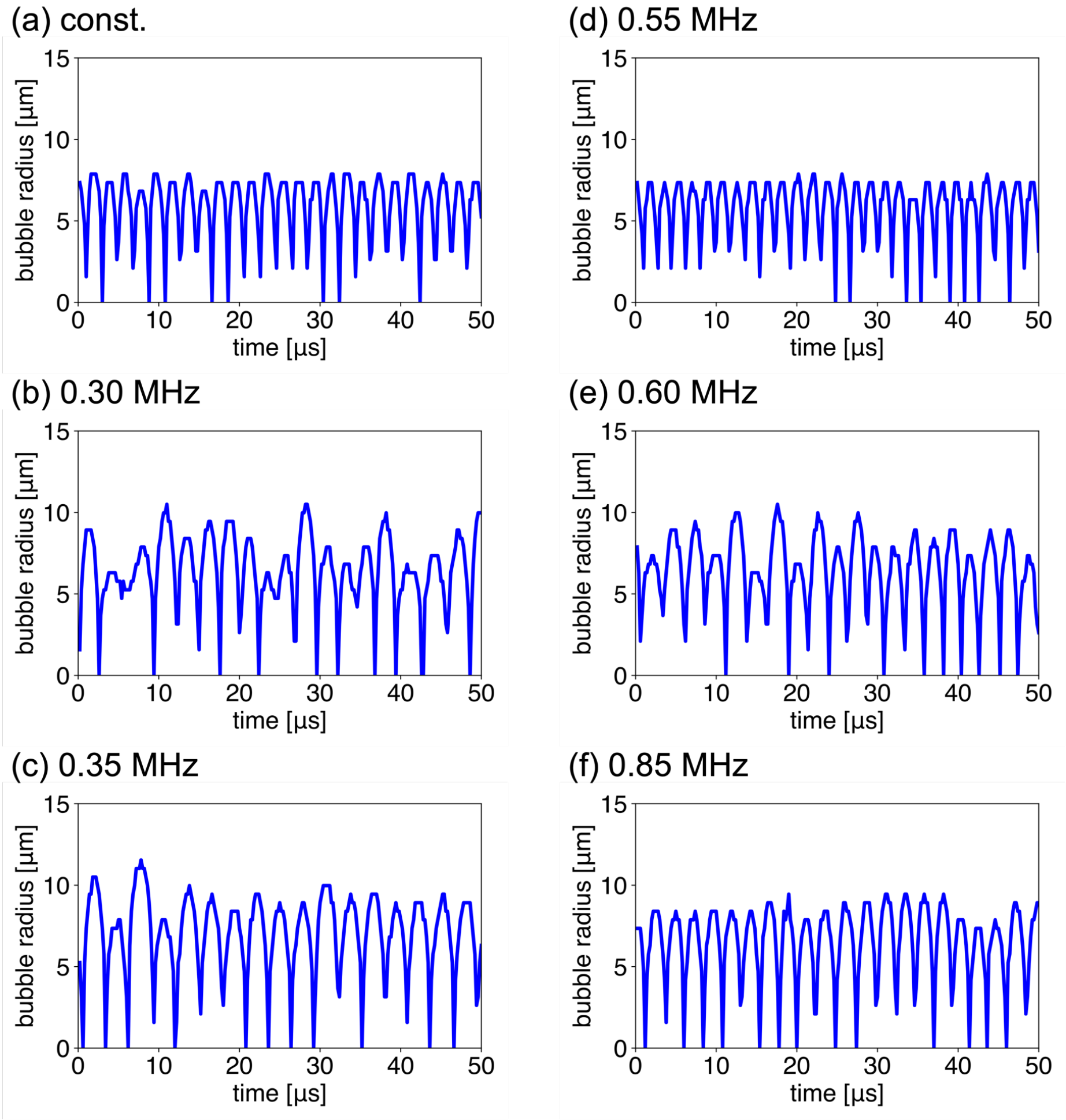

**Figure 3.** Temporal evolution of the bubble radius for (a) a constant laser power of 30 mW and laser power modulation between 0 and 60 mW at (b) 0.30 MHz, (c) 0.35 MHz, (d) 0.55 MHz, (e) 0.60 MHz, and (f) 0.85 MHz.

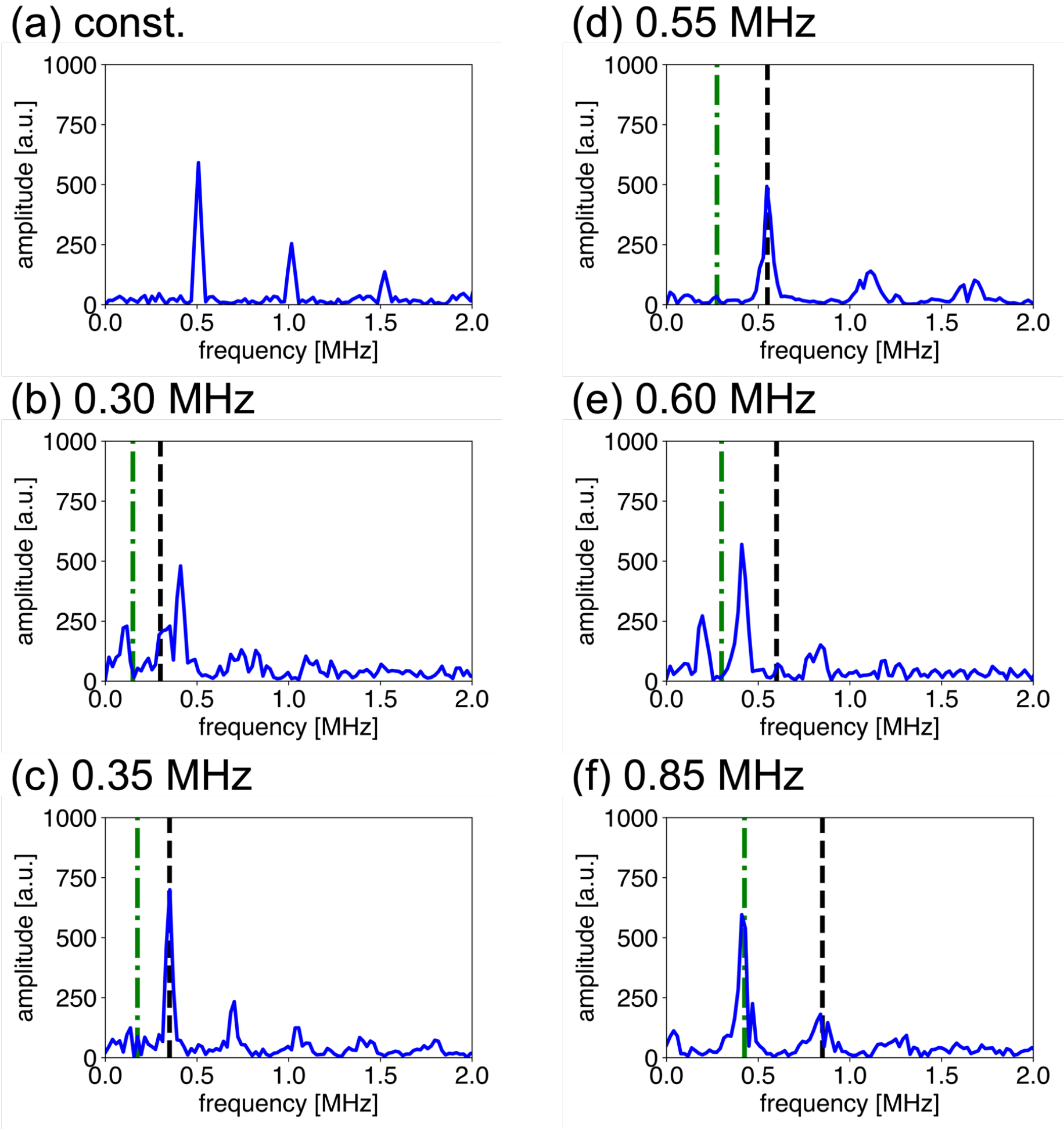

**Figure 4.** Fourier spectra corresponding to the bubble-radius evolutions shown in Figure 3: (a) constant laser power of 30 mW and laser power modulation between 0 and 60 mW at (b) 0.30 MHz, (c) 0.35 MHz, (d) 0.55 MHz, (e) 0.60 MHz, and (f) 0.85 MHz. The black dashed lines indicate the laser power modulation frequency, and the green dash-dotted lines indicate half of the laser power modulation frequency.

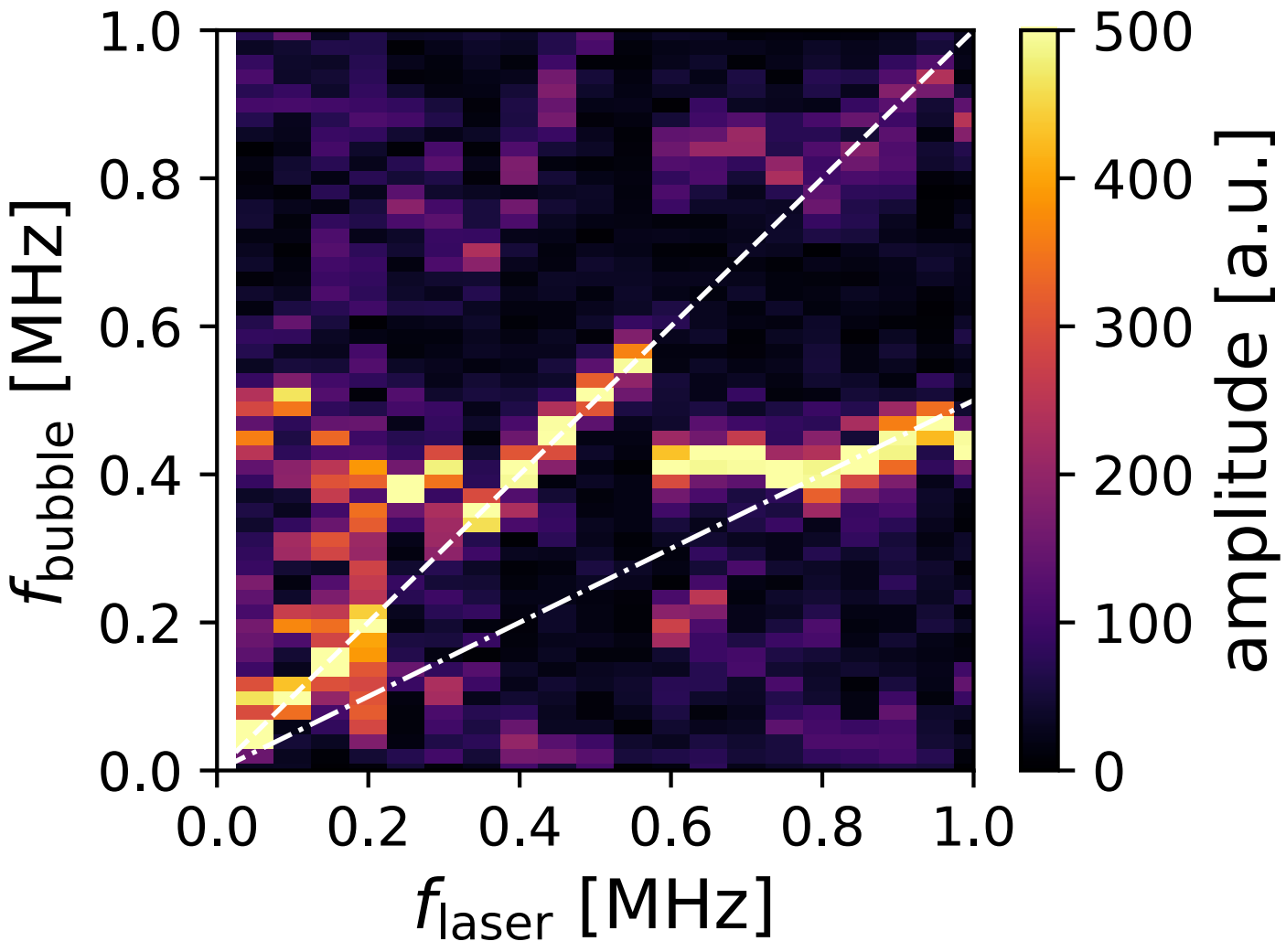

**Figure 5.** Colormap of the bubble oscillation frequency as a function of the laser power modulation frequency. Brighter regions indicate the dominant oscillation components of the bubble. The white dashed and dash-dotted lines denote the conditions $f_{\text{laser}} = f_{\text{bubble}}$ and $f_{\text{laser}} = 2 f_{\text{bubble}}$, respectively.

## 3.2. Numerical Model of Bubble Oscillations

To clarify the mechanism responsible for the frequency locking of the bubble oscillations, a simplified numerical model was constructed. **Figure 6**(a) shows a schematic of the proposed model. Details of the model are provided in **Section S2** of the Supporting Information. The present model extends those proposed by Li *et al.*[25] and in our previous work.[27] We consider a hemispherical bubble with radius $R$ and temperature $T_1$. The bubble contains water vapor and a fixed amount of air and is assumed to oscillate only in the radial direction. Throughout the calculation, the partial pressure of water vapor inside the bubble was assumed to be equal to the saturated vapor pressure at the bubble temperature $T_1$. Accordingly, both the temporal change in the number of moles of water vapor and the latent heat associated with phase change were considered. Furthermore, by considering heat transfer from the heat source to the bubble, $P_1$, and heat dissipation from the bubble to the surrounding liquid, $P_2$, an energy balance based on the first law of thermodynamics was formulated. Together with the Keller–Miksis equation governing bubble dynamics, the temporal evolutions of $R$ and $T_1$ were calculated numerically.

The main difference from our previous model lies in the treatment of heat transfer between the heat source and the bubble. The self-sustained oscillation of the bubble is considered to originate from intense heat transfer from the heat source to the bubble, which occurs only when the bubble radius becomes smaller than that of the heated region, allowing the liquid to come into contact with the heated region. [25, 27] While the heated region is covered by the gas phase, heat transfer from the heat source to the bubble is suppressed by the thermal insulation provided by the gas. In contrast, when the bubble radius becomes smaller than that of the heated region, the liquid re-establishes contact with the heated substrate, allowing thermal energy to be transferred efficiently to the bubble through evaporation. In our previous model, all photothermal energy generated by laser irradiation was assumed to be supplied directly to the bubble only when the bubble radius $R$ was smaller than the laser spot radius $w$. This simplified treatment provided a rough representation of the rapid heat transfer that occurred only when the bubble became sufficiently small and successfully reproduced the experimentally observed oscillatory behavior. Because the photothermal heat input was temporally constant in the previous study, the phenomenon could be satisfactorily modeled without explicitly modeling the heat source or its temperature. However, in this study, the incident laser power was switched periodically between the on and off states. Consequently, if the photothermal energy were supplied directly to the bubble, as in the previous model, the heat input would become zero during the laser-off period. Such a model would not satisfactorily reproduce the experimentally observed bubble dynamics.

To overcome this limitation, we introduced a cylindrical glass region on the substrate side with temperature $T_2$. The photothermal energy generated by laser irradiation was first deposited in this glass region, allowing thermal energy to be temporarily stored before being transferred to the bubble. Consequently, part of the stored thermal energy remains in the glass even after the laser is turned off and can subsequently be transferred to the bubble when the liquid re-establishes contact with the heated region. The radius and thickness of this region are denoted by $w$ and $d$, respectively, and are maintained as constant during the calculation of the bubble-radius evolution. We set $w = 5$ μm based on the laser spot radius. The value of $d$ is specified later. The presence of the 50-nm-thick $FeSi_2$ thin film is neglected here. The heat generation of $P_0$ occurs in the glass region owing to photothermal heating. Here, $P_0 = A \ P_L$, where $A$ is the optical absorption of the thin film and $P_L$ is the incident laser power. The temporal evolution of the glass temperature $T_2$ was numerically determined from the energy balance among the photothermal heat generation $P_0$, heat transfer $P_1$, and heat dissipation $P_3$. The heat transfer $P_1$ is assumed to be zero when $R \geq w$. When $R < w$, it is given by $P_1 = \pi \ w^2 \ h_1 \ (T_2 - T_1)$, where $h_1$ is the effective heat transfer coefficient between the glass and the bubble when $R < w$. The value of $h_1$ is discussed later in this paper. The heat dissipation from the glass is given by $P_2 = (2 \ \pi \ w \ d + \pi \ w^2) \ h_2 \ (T_2 - T_\infty)$, where $T_\infty$ is the ambient temperature and $h_2$ is the effective heat transfer coefficient between the glass region and the surrounding liquid. The value of $h_2$ will be discussed later in this paper. Using this model, we numerically calculated the temporal evolution of $R$, $\dot{R}$, $T_1$, and $T_2$ under temporally modulated laser irradiation.

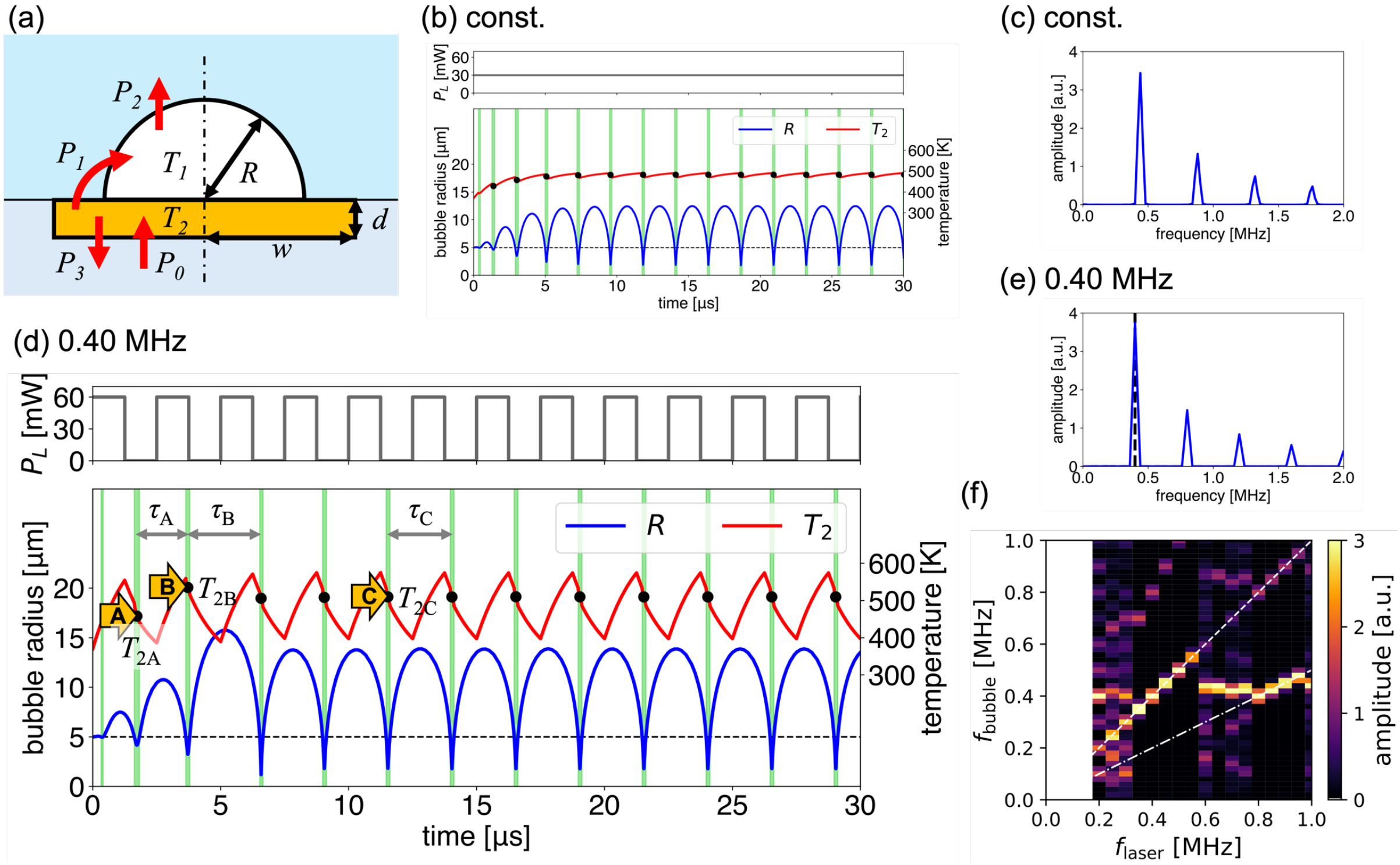

**Figure 6.** (a) Schematic of the numerical model. (b) Numerical results for the temporal evolution of the bubble radius $R$ (blue line) and glass temperature $T_2$ (red line) under a constant laser power of 30 mW. The horizontal black dashed line indicates $w = 5$ μm. The vertical green shaded regions indicate the periods during which $R < w$, during which heat transfer occurs between the substrate and the bubble. The black circles denote the values of $T_2$ at the minima of $R$. (c) Fourier spectrum calculated from the steady-state bubble-radius oscillation obtained under the same conditions as in (b). (d) Numerical results for the temporal evolution of $R$ (blue line) and $T_2$ (red line) under laser power modulation between 0 and 60 mW at 0.40 MHz. The symbols and shaded regions are the same as those in (b). (e) Fourier spectrum calculated from the steady-state bubble-radius oscillation obtained under the same conditions as in (d). (f) Calculated colormap of the bubble oscillation frequency as a function of the laser power modulation frequency, corresponding to the experimental results shown in Figure 5. Brighter regions indicate the oscillation components of the bubble. The white dashed and dash-dotted lines represent $f_{laser} = f_{bubble}$ and $f_{laser} = 2 f_{bubble}$, respectively.

### 3.3. Parameter Estimation and Model Validation

The proposed model includes three parameters that must be determined: $d$, $h_1$, and $h_2$. First, the order of magnitude of each parameter was estimated. The thickness of the cylindrical glass region, $d$, was estimated to be on the order of the thermal diffusion length, $L_1 = \sqrt{\alpha_s \tau_e}$, where $\alpha_s$ is the thermal diffusivity of the glass substrate and $\tau_e$ is the characteristic duration of heat transfer between the bubble and the substrate. Nguyen *et al.*[38] generated and sustained self-oscillating vapor-rich bubbles at a frequency of 0.16 MHz using a microelectrode heater operated under a constant heat input. They reported that the electrode temperature decreased only during a brief period of each oscillation cycle, when the bubble reached its minimum radius. The temperature reached its minimum approximately 0.5 μs after the onset of the temperature decrease, with the most rapid temperature decrease occurring over approximately 0.1 μs. Although the oscillation frequency reported by Nguyen *et al.* was somewhat lower than that observed in the present study, the underlying phenomena were closely related. Therefore, we assume that heat transfer between the bubble and the substrate in the present study also occurs over a similar timescale. Based on this characteristic timescale, the corresponding thermal diffusion length was estimated to be 0.2–0.5 μm. Therefore, $d$ is expected to be on the order of a few tenths of a micrometer. Next, the effective heat transfer coefficient between the cylindrical glass region and the surrounding substrate, $h_2$, is expected to be on the order of $h_2 \sim k_s / L_2$, where $k_s$ is the thermal conductivity of the glass substrate, and $L_2$ is the characteristic distance from the cylindrical region to the location where the temperature rise decreases to $(T_2 - T_\infty)/e$. In our previous study, COMSOL Multiphysics was used to simulate the time-averaged temperature distribution around a self-oscillating vapor-rich bubble under experimental conditions similar to those used in the present study.[30] In that simulation, the flow generated by the bubble was considered, demonstrating that bubble-induced convection significantly cooled the region surrounding the heat source. Using the COMSOL model developed in our previous study, the time-averaged temperature distribution was recalculated under the experimental conditions used in this study. Based on the resulting temperature distribution within the glass substrate, the characteristic distance $L_2$ was estimated to be approximately 3–5 μm (see **Section S3**, Supporting Information). This corresponds to an estimated $h_2$ of approximately $3 \times 10^5$–$5 \times 10^5$ W $m^{-2}$ $K^{-1}$. Therefore, $h_2$ is expected to be of this order of magnitude. Finally, for the heat transfer coefficient between the glass substrate and the bubble, $h_1$, conventional heat transfer coefficients reported for subcooled boiling are typically on the order of $10^4$–$10^5$ W m$^{-2}$ K$^{-1}$.[39] However, $h_1$ in the present model represents an effective heat transfer coefficient that is active only during the short period when the bubble radius becomes sufficiently small for the liquid to contact the heated substrate. In addition, the present system involves the generation of a single bubble using a micrometer-scale heat source under highly subcooled conditions, which differs substantially from conventional boiling configurations. As the resulting transient and highly localized heat transfer can be much more intense than the cycle-averaged heat transfer represented by conventional boiling heat transfer coefficients, parameter values considerably larger than the conventional range were also explored.

Each model parameter was further examined based on simulation results obtained under a temporally constant laser power of $P_L$ = 30 mW. Among the three model parameters, $h_2$ had the strongest effect on the glass region temperature $T_2$; a smaller value of $h_2$ resulted in a higher substrate temperature $T_2$ (see **Section S4**, Supporting Information). For example, when $h_2 = 1 \times 10^5$ W m$^{-2}$ K$^{-1}$, $T_2$ exceeded 1000 K, whereas when $h_2 = 6 \times 10^5$ W m$^{-2}$ K$^{-1}$, it remained around 400 K. In the experiments by Nguyen *et al.*, the heater temperature varied between approximately 520 and 550 K.[38] Therefore, the subsequent analysis focused on values of $h_2$ between $3 \times 10^5$ and $6 \times 10^5$ W m$^{-2}$ K$^{-1}$, which yielded substrate temperatures in the range of approximately 450–600 K, consistent with the experimental observations. The effect of $h_1$ was also investigated. As shown in Supporting Information **Section S5**, even a large variation in $h_1$ from $1 \times 10^5$ to $1 \times 10^7$ W m$^{-2}$ K$^{-1}$ changes the time-averaged value of $T_2$ by less than 5 K. As $h_1$ increased, the oscillation amplitudes of both $R$ and $T_2$ increased. When $h_1$ is on the order of $1 \times 10^6$ W m$^{-2}$ K$^{-1}$, the bubble oscillation frequency falls within the range of 0.39–0.52 MHz, which is close to the experimental results. Therefore, $h_1$ was considered to be on this order. The influence of $d$ was then investigated over the range of 0.1–1.0 μm (see **Section S6**, Supporting Information). As $d$ increased from 0.1 to 1.0 μm, the time-averaged substrate temperature $T_2$ decreased from 495 to 451 K, while the oscillation amplitude of $T_2$ decreased from 68 to 7 K. In the present study, $d$ = 0.4 μm was selected, for which the oscillation amplitude of $T_2$ was 21 K. Finally, the candidate parameter sets obtained from the constant-power (30 mW) analysis were further evaluated under the laser power modulation conditions used in the experiments (0–60 mW). With $d$ = 0.4 μm fixed, $h_1$ and $h_2$ were systematically varied, and $h_1 = 4 \times 10^6$ W m$^{-2}$ K$^{-1}$ and $h_2 = 5.3 \times 10^5$ W m$^{-2}$ K$^{-1}$ were selected to provide the best agreement with the experimental results shown in Figure 5. The resulting calculated frequency map, together with representative temporal variations in $R$ and their Fourier spectra, is presented in Figure 6(b)–6(f). These characteristics are discussed below. Although other combinations of $h_1$, $h_2$, and $d$ within the plausible ranges discussed in the preceding paragraph can reproduce the experimental observations, they do not alter the essential features of the numerical results discussed below. Therefore, the following discussion is based on the selected parameter set.

Figure 6(b) shows the simulation results obtained under a temporally constant input power of $P_L$ = 30 mW using the final parameter set of $h_1 = 4 \times 10^6$ W m$^{-2}$ K$^{-1}$, $h_2 = 5.3 \times 10^5$ W m$^{-2}$ K$^{-1}$, and $d$ = 0.4 μm. The gray line represents the laser power, which was maintained at 30 mW throughout the simulation. The blue line represents the temporal evolution of $R$, and the red line represents that of $T_2$. Both $R$ and $T_2$ reached a quasi-steady state after approximately 5 μs. As intended, the parameter adjustment resulted in $T_2$ remaining at approximately 500 K. The horizontal black dashed line indicates $w$ = 5 μm. When $R$ becomes smaller than this value, heat transfer occurs between the substrate and the bubble. The vertical green shaded regions indicate the periods during which $R < w$, and the black circles denote the values of $T_2$ at the minima of $R$. After the bubble oscillation reached a steady state, the duration of heat transfer was approximately 0.18 μs, during which $T_2$ decreased by 21 K. To ensure consistency with the analysis of the experimental data, a 300 μs numerical simulation was performed, and the Fourier transform was calculated from the last 50 μs of the calculated $R(t)$ data after applying a Hann window. Figure 6(c) shows the resulting spectrum, from which the bubble oscillation frequency was determined to be 0.44 MHz. Although the final parameter values were determined primarily by comparison with the laser power modulation experiments (Figure 5), after the plausible parameter ranges had first been narrowed using the constant-irradiation results, the model also predicted the oscillation frequency under constant laser irradiation to be of the correct order of magnitude, yielding 0.44 MHz compared with the experimental value of approximately 0.51 MHz.

Figure 6(d) shows a representative numerical result obtained under the laser power modulation conditions. The input laser power, $P_L$, was switched between 0 and 60 mW at a modulation frequency of 0.40 MHz. Because the input power was temporally modulated, the substrate temperature $T_2$ increased and decreased periodically. Focusing on the temporal evolution of $R$, the oscillation period converged to a steady value after approximately 7 μs. In the quasi-steady state, the oscillation period of the bubble coincided with the modulation period of the laser power. The Fourier spectrum of the temporal variation in $R$ in the quasi-steady state, calculated in the same manner as that shown in Figure 6(c), is shown in Figure 6(e). The vertical black dashed line indicates the modulation frequency of the input laser power, $P_L$, which coincides with the dominant peak in the calculated spectrum. Furthermore, the laser power modulation frequency, $f_{\text{laser}}$, was systematically varied in the numerical simulations, and Fourier spectra, such as that shown in Figure 6(e), were calculated for each modulation frequency. The resulting spectra are summarized as a colormap in Figure 6(f), where the vertical axis, $f_{\mathrm{bubble}}$, represents the frequency of each Fourier spectrum, and the bright regions indicate the dominant oscillation frequencies of the bubble. Here, simulations were not performed for modulation frequencies from 0.05 to 0.15 MHz, where the bubble disappeared during the laser-off period as shown in Section S1 of the Supporting Information, because such behavior is not accounted for in the present model. Comparison with Figure 5 shows good agreement between the experimental and numerical spectra. In particular, the simulations successfully reproduce the experimentally observed transition from 1:1 frequency locking at 0.35–0.55 MHz to an unlocked regime between 0.60 and 0.75 MHz, followed by 2:1 frequency locking between 0.80 and 0.95 MHz, and the disappearance of frequency locking near 1.0 MHz. In the following, we examine the numerical results in more detail to clarify why such frequency-locking behavior occurs.

## 3.4. Mechanism and Frequency Range of Bubble Oscillation Locking

Because the numerical model successfully reproduced the synchronization between the laser power modulation and bubble oscillation observed experimentally, we next examined the synchronization mechanism in more detail. The black circles in Figure 6(d) indicate the substrate temperature $T_2$ when the bubble radius reaches its minimum. It should be noted that heat transfer from the substrate to the bubble occurs during the period when the bubble radius is smaller than $w = 5$ μm, and the substrate temperature $T_2$ during this period is therefore relevant to the subsequent bubble oscillation. For convenience, however, we use $T_2$ at the instant when the bubble radius reaches its minimum as a representative value. A higher substrate temperature during this heat-exchange period results in a larger amount of heat being transferred to the bubble, leading to a larger oscillation amplitude immediately after re-expansion and, consequently, a longer time until the next collapse. For example, let the representative substrate temperatures at the locations indicated by the orange arrows A, B, and C be denoted by $T_{2\mathrm{A}}$, $T_{2\mathrm{B}}$, and $T_{2\mathrm{C}}$, respectively. These satisfy $T_{2\mathrm{A}} < T_{2\mathrm{C}} < T_{2\mathrm{B}}$. The corresponding oscillation periods immediately afterward, indicated by the gray arrows as $\tau_{\mathrm{A}}$, $\tau_{\mathrm{B}}$, and $\tau_{\mathrm{C}}$, satisfy $\tau_{\mathrm{A}} < \tau_{\mathrm{C}} < \tau_{\mathrm{B}}$. These results demonstrate that the substrate temperature during the heat-exchange period plays a key role in determining the oscillation period and, consequently, the oscillation frequency of the bubble. For frequency locking to occur, the temporal variation of $T_2$ must include a temperature, denoted by $T_{2\mathrm{C}}$, that yields an oscillation period satisfying $\tau_{\mathrm{C}} = 1/f_{\mathrm{laser}}$. Although $T_{2\mathrm{C}}$ occurs twice during each modulation cycle, once while $T_2$ increases and once while it decreases, synchronization occurs during the latter. This gives rise to a negative-feedback mechanism that stabilizes the frequency locking. Suppose that the timing of bubble collapse is slightly delayed, such that the substrate temperature at the bubble minimum becomes $T_{2B}$, which is higher than $T_{2C}$. Because $\tau_B > \tau_C = 1/f_{laser}$, the next bubble minimum occurs at a slightly later phase than $T_{2B}$. As $T_2$ decreases at this stage, the substrate temperature at the next bubble minimum becomes lower than $T_{2B}$, driving the system back toward $T_{2C}$. Conversely, if the substrate temperature at the bubble minimum is lower than $T_{2C}$, the oscillation period is shorter than $1/f_{laser}$. Consequently, the next bubble minimum occurs at a slightly earlier phase along the decreasing portion of the $T_2$ cycle. The substrate temperature at the next bubble minimum therefore increases, again driving the system toward $T_{2C}$. Thus, deviations in the oscillation phase in either direction are corrected by the same feedback mechanism. This negative feedback stabilizes the oscillation period at $\tau = 1/f_{laser}$, thereby producing frequency locking between the bubble oscillation and the laser power modulation.

A comparison of the results obtained at different laser power modulation frequencies further highlights the importance of the substrate temperature during the heat-exchange period. **Figure 7** shows the calculated temporal evolutions of $R$ and $T_2$ after the transient response has decayed for various modulation frequencies, $f_{laser}$. The colored curves and symbols are the same as those in Figure 6(d). Figure 7(a) shows the case of $f_{laser}$ = 0.30 MHz, for which synchronization does not occur between the laser power modulation and bubble oscillation. The black circles, which indicate the values of $T_2$ at the bubble minimum, do not converge to a constant value but continue to vary with time. Consequently, the bubble oscillation periods remain unstable. This behavior is consistent with the experimentally measured temporal evolution of the bubble radius at $f_{laser}$ = 0.30 MHz shown in Figure 3(b), where the oscillation amplitude does not become steady. Consider the black circle indicated by the yellow arrow A, which represents the substrate temperature at the bubble minimum and is located near the maximum temperature in the $T_2$ oscillation. Because this is the highest substrate temperature reached during the modulation cycle, it corresponds to the longest oscillation period attainable by the bubble under the present conditions. However, even this maximum period remains shorter than the laser power modulation period, $1/f_{laser}$. Consequently, synchronization cannot occur at this modulation frequency. In contrast, Figure 7(b) shows that, at $f_{laser}$ = 0.35 MHz, synchronization is achieved when the bubble minimum occurs at the substrate temperature indicated by yellow arrow B. At this temperature, the bubble oscillation period becomes equal to the laser power modulation period, resulting in 1:1 frequency locking. Furthermore, a comparison of Figure 7(b)–7(d) shows that the values of $T_2$ at the bubble minima, used here as representative values of the substrate temperature during the heat-exchange periods, decrease as $f_{\mathrm{laser}}$ increases. In other words, frequency locking is maintained throughout the range $f_{\mathrm{laser}}$ = 0.35–0.55 MHz by adjusting the substrate temperature during the heat-exchange period such that the resulting oscillation period becomes equal to $1/f_{\mathrm{laser}}$. As shown in Figure 7(e), synchronization disappears at $f_{\mathrm{laser}}$ = 0.60 MHz. Consider the substrate temperature at the bubble minimum, indicated by the black circle marked with yellow arrow E, which is located near the minimum temperature in the $T_2$ oscillation. Because this is the lowest substrate temperature reached during the modulation cycle, it corresponds to the shortest oscillation period attainable by the bubble under the present conditions. Nevertheless, even this minimum period remains longer than the laser power modulation period, $1/f_{\mathrm{laser}}$. Therefore, synchronization cannot be achieved. These results indicate that the range over which $T_2$ varies determines the range of modulation frequencies over which synchronization is possible.

As the modulation frequency increases further, synchronization reappears at $f_{\mathrm{laser}}$ = 0.80 MHz, as shown in Figure 7(f). However, in this case, the bubble oscillates at half the laser power modulation frequency. As indicated by yellow arrow F, the bubble minima initially align with the higher-temperature portion of the $T_2$ oscillation. As the modulation frequency increases to 0.95 MHz, the bubble minima shift toward the lower-temperature portion of the $T_2$ oscillation, as indicated by yellow arrow G in Figure 7(g). Finally, at $f_{\mathrm{laser}}$ = 1.00 MHz, as shown in Figure 7(h), the range of substrate temperatures covered by the $T_2$ oscillation no longer includes a temperature capable of producing oscillations synchronized with the laser modulation, and frequency locking disappears. Thus, synchronization in the range $f_{\mathrm{laser}}$ = 0.80–0.95 MHz can be understood by the same mechanism as that operating in the range of 0.35–0.55 MHz. In summary, the substrate temperature during the heat-exchange period plays a key role in determining the bubble oscillation period, and frequency locking can be achieved by appropriately modulating this temperature. Moreover, the present mechanism suggests that, because bubble collapse is synchronized with the decrease in substrate temperature, not only frequency locking but also oscillation-phase locking may, in principle, be realized. Although fluctuations in the oscillation period and phase remained in the present experiments, the proposed mechanism provides a basis for future phase synchronization of bubble oscillations.

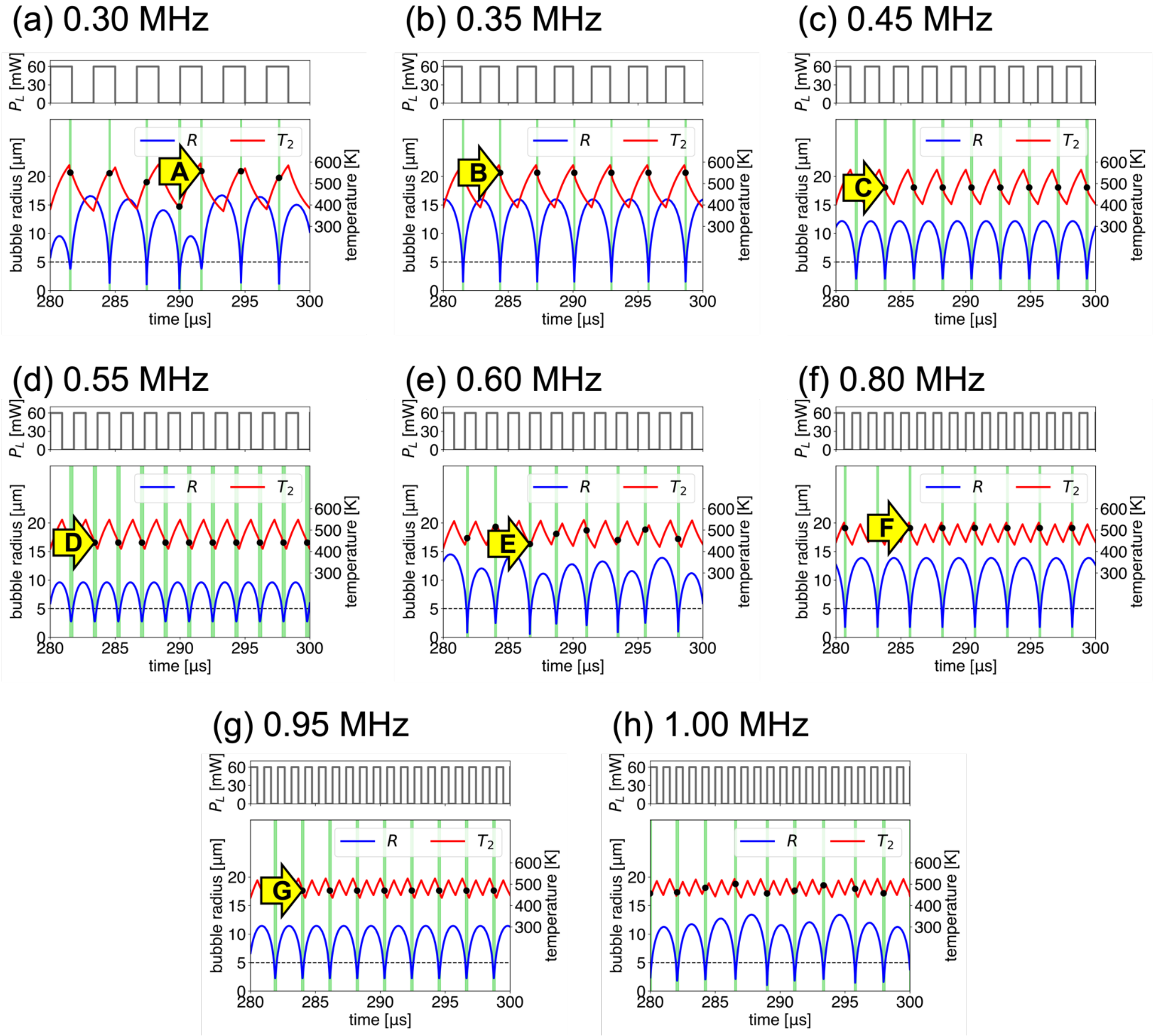

**Figure 7.** Calculated temporal evolutions of the bubble radius, $R$, and substrate temperature, $T_2$, after the initial transient has decayed for laser power modulation frequencies of (a) 0.30, (b) 0.35, (c) 0.45, (d) 0.55, (e) 0.60, (f) 0.80, (g) 0.95, and (h) 1.00 MHz. The line colors and symbols are the same as those in Figure 6(d). Yellow arrows (A–G) indicate selected black circles representing the substrate temperature $T_2$ at the bubble minima, which are referred to in the discussion.

## 4. Conclusion

In this study, we investigated the oscillatory behavior of photothermally generated microbubbles under temporally modulated laser heating. Under constant laser irradiation, the bubbles exhibited stable self-excited oscillations at approximately 0.5 MHz. When the laser power was temporally modulated, the bubble oscillation synchronized with the modulation frequency, exhibiting multiple frequency-locking states, including $f_{\text{laser}} = f_{\text{bubble}}$ and $f_{\text{laser}} = 2 f_{\text{bubble}}$. To clarify the synchronization mechanism, we developed a simplified numerical model that accounts for transient thermal energy storage in the glass substrate. The model successfully reproduced the experimentally observed transitions between frequency-locked and unlocked regimes over the laser power modulation frequency range of 0.3–1.0 MHz. The simulations revealed that the substrate temperature during the heat-exchange period plays a key role in determining the subsequent oscillation period. Frequency locking occurred when the substrate temperature during the heat-exchange period resulted in a bubble oscillation period equal to one or two laser power modulation periods. These findings demonstrate that temporal modulation of photothermal heating provides a simple and effective means of tuning the oscillation frequency of photothermally generated microbubbles. This approach may provide a basis for selectively controlling the oscillation frequencies and phases of individual bubbles in bubble arrays, thereby enabling programmable collective dynamics and microfluidic applications.

## Acknowledgements

This study was supported by JST FOREST Program (Grant Numbers JPMJFR203N and JPMJFR2140). It was also financially supported by a collaborative research project between Kyoto University and Mitsubishi Electric Corporation on Evolutionary Mechanical System Technology.

## Data Availability Statement

The data that support the findings of this study are available from the corresponding author upon reasonable request.

## Supporting Information

Supporting Information is available from the Wiley Online Library or from the author. See the supplementary material for Section S1: Temporal evolution of the bubble radius at laser modulation frequencies from 0.05 to 0.15 MHz; Section S2: Numerical model for bubble oscillation; Section S3: Numerical simulation of the temperature distribution in the glass substrate; Section S4: Dependence of the numerical results on $h_2$; Section S5: Dependence of the numerical results on $h_1$; and Section S6: Dependence of the numerical results on $d$.